%% file: main.tex
\documentclass[11pt,letterpaper]{article}
\usepackage{defs}

\title{Nonlinear Gates Help Compute Linear Boolean Maps}
\author{
   Nikolai Chukhin
   \thanks{JetBrains Research. Email: \url{buyolitsez1951@gmail.com}}
   \and
   Alexander S. Kulikov
   \thanks{JetBrains Research. Email: \url{alexander.s.kulikov@gmail.com}}
}
\date{}

\begin{document}
\maketitle
\input{sections/abstract}
\input{sections/introduction}
\input{sections/table}
\input{sections/description}
\input{sections/counting}
\input{sections/ai_disclosure}
\bibliographystyle{alpha}
\bibliography{refs}
\end{document}

%% file: sections/abstract.tex
\begin{abstract}
	Every linear map $x\mapsto Ax$ over $\F$ can be~computed by~a~circuit consisting of~\XOR{} gates only.
	The question is~whether nonlinear gates, such as~\AND{}, can make the circuit smaller.
	This question has been studied since~1965 and has remained open.
	No~matrix was known for which nonlinear gates save even a~single gate.

	We~show that \AND{} gates do~help.
	In~fact, there exist binary matrices $A$ for which \AND{} gates save a~constant fraction of~the gates needed to~compute $Ax$.
\end{abstract}

%% file: sections/introduction.tex
\section{Nonlinear Gates for Linear Maps}

Every output of~a~linear map $x\mapsto Ax$ over $\F$, where $A$ is~a~binary matrix, is~a~parity of~some of~the input bits, so~the map can be~computed by~a~circuit consisting of~\XOR{} gates only.
Such \XOR{} circuits, also known as~linear circuits or~linear straight-line programs, have been studied since the early 1960s (see the survey of~Jukna and Sergeev~\cite{JS13}).
However, a~circuit computing $Ax$ does not have to~be~linear: it~may use nonlinear gates, such as~\AND{}, as~long as~all nonlinear terms cancel at~the outputs.
Can this make the circuit smaller?

Formally, let $L(A)$ be~the minimum number of~two-input \XOR{} gates in~a~circuit computing $Ax$ over $\F$, and let $C(A)$ be~the minimum when we~allow all $16$ Boolean functions of~two bits.
Clearly $C(A)\le L(A)$.
Is~there a~matrix for which $C(A) < L(A)$?

\paragraph{\XOR{} circuits.}
Lupanov~\cite{Lupanov56} and Nechiporuk~\cite{Nechiporuk63} proved that $L(A)=O(n^2/\log n)$ for every $n\times n$ matrix~$A$ (see also~\cite{Savage74}), and by~a~counting argument, this bound is~tight for almost all matrices~\cite{JS13}.
Yet, for explicit $n\times n$ matrices, only linear lower bounds are known: Chashkin~\cite{Chashkin94} proved $L(A)\ge3n-o(n)$ (see~\cite{GKW21}), and Sergeev~\cite{Sergeev25} recently improved this bound to~$5n-o(n)$.
See~\cite{AKW90,GHKPV13} for lower bounds on~the wire complexity of~constant-depth \XOR{} circuits with unbounded fan-in, \cite{Valiant77} for the link between log-depth \XOR{} circuits and matrix rigidity, and~\cite{BMP13,BF15,FGJKKK16} for cancellation-free \XOR{} circuits.

\paragraph{Nonlinear gates.}
Over an~infinite field, if~each gate may compute any linear combination of~its two inputs, multiplication gates cannot reduce the minimum circuit size for $Ax$ (see~\cite[Proposition~2]{NW95} for the wire complexity version and~\cite{Winograd70,Strassen73,BM75,BCS97,KS21} for background).
Over $\F$, the question has been studied for more than sixty years and has remained open.
Already in~1965, Mityagin and Sadovskii~\cite{MS65} announced a~proof that \AND{} gates do~not help either; however, the proof contained a~mistake (see~\cite{GS10}).
Since then, the question has been stated as~an~open problem several times~\cite{GS10,BMP13}.
To~our knowledge, no~matrix $A$ with $C(A)<L(A)$ was known.

It~remains open whether there is~a~universal constant $c$ such that $L(A)\le c\cdot C(A)$ for every matrix~$A$~\cite{Valiant77}.
Related work studies the wire complexity of~bounded-depth circuits with unbounded fan-in~\cite{Cherukhin08,Jukna10,JS11,Drucker12,Jukna12,GHKPV13,JS13} and the complexity of~data structures~\cite{DGW19,KW20,Ko25}.

\subsection{Our Results}
We~show that \AND{} gates do~help to~compute linear maps over $\F$.

\begin{restatable}{theorem}{thmmain}\label{thm:main}
	There is~a~constant $\varepsilon>0$ such that, for every sufficiently large~$n$, there is~a~square matrix $A_n\in\F^{n\times n}$ with
	\[ L(A_n)>(1+\varepsilon)C(A_n), \]
	and $C(A_n)=\Theta(n)$.
\end{restatable}

In~fact, $A_nx$ can be~computed by~an~\XOR{}/\AND{} circuit of~size less than $L(A_n)/(1+\varepsilon)$ with at~most one \AND{} gate on~each path from an~input to~an~output.
Moreover, $A_n^2=I$ for all these matrices.
We~can generate such a~matrix in~randomized polynomial time with failure probability at~most $2^{-\Omega(n\log n)}$ (\Cref{sec:proof}).

\subsection{Proof Overview}
Our construction exploits the flaw in~the proof of~Mityagin and Sadovskii~\cite{MS65} that \AND{} gates do~not help, so~we~start by~presenting their incorrect argument.

Take a~circuit of~\XOR{} and \AND{} gates (which may also use the constant one), and suppose that it~computes a~linear map of~$x\in\F^d$.
We~represent the function computed at~each gate by~its unique multilinear polynomial over~$\F$.
The sum of~its monomials of~degree one is~called its \emph{linear part}; this is~a~parity $a\cdot x$ for some $a\in\F^d$.
Mityagin and Sadovskii go~through the gates and replace each of~them by~at~most one \XOR{} gate that computes the linear part of~the old gate from the linear parts of~its two inputs.
If~this were possible, we~would get a~circuit of~\XOR{} gates of~at~most the same size, and it~would compute the same map.

For an~\XOR{} gate, this is~easy: the linear part of~a~sum is~the sum of~the linear parts.
For an~\AND{} gate, let $a\cdot x$ and $b\cdot x$ be~the linear parts of~its two inputs.
Mityagin and Sadovskii write that the linear part of~the product is~the sum of~two terms: $a\cdot x$ times the constant term of~the second input, and $b\cdot x$ times the constant term of~the first input.
Since the constant terms are zero or~one, this sum is~$0$, $a\cdot x$, $b\cdot x$, or~$a\cdot x+b\cdot x$, and so~it~takes at~most one \XOR{} gate.

However, as~Nechiporuk noticed (see~\cite{GS10}), one term is~lost here.
The product $(a\cdot x)(b\cdot x)$ of~the two linear parts also has monomials of~degree one: since $x_j^2=x_j$, it~contains $a_jx_j\cdot b_jx_j=a_jb_jx_j$ for every $j\in[d]$.
So, the linear part of~the product has a~third term $(a\odot b)\cdot x$, where $\odot$ denotes coordinatewise multiplication.
Gashkov and Sergeev~\cite{GS10} used this term to~give an~example of~a~map, though not a~linear one, that has a~smaller circuit than its linear part.

This term is~what our \XOR{}/\AND{} circuit uses to~beat every \XOR{} circuit.
Suppose we~have computed two parities $a\cdot x$ and $b\cdot x$, where $a,b\in\F^d$, and feed them into an~\AND{} gate.
Then the linear part of~the product is~$(a\odot b)\cdot x$.
Hence, we~can use one \AND{} gate to~compute the parity $(a\odot b)\cdot x$ if~we~can later remove the quadratic part of~the product efficiently.
In~the product, the coefficient of~$x_jx_l$ for $j<l$ is~$a_jb_l+a_lb_j=(a_j+b_j)(a_l+b_l)+a_ja_l+b_jb_l$.
Thus, writing $Q_x(c)=\sum_{j<l}c_jc_lx_jx_l$, we~get
\begin{equation}\label{eq:identity}
	(a\odot b)\cdot x=(a\cdot x)(b\cdot x)+Q_x(a)+Q_x(b)+Q_x(a+b).
\end{equation}

Take a~list $(a_1,b_1),\ldots,(a_k,b_k)$ of~pairs of~vectors in~$\F^d$ and let $B$ be~the matrix with rows $a_i\odot b_i$.
Computing the two parities and the three quadratic polynomials in~\eqref{eq:identity} for each pair may cost more than computing $Bx$ directly.
We~therefore embed $Bx$ into a~larger linear map $A(x,z)=(Fx,\,Bx+Gz)$.
The extra outputs $Fx$ include the parities $a_i\cdot x$ and $b_i\cdot x$, and we~choose the sums $Gz$ of~new input bits so~that we~can cancel the quadratic terms at~little extra cost.

Our \XOR{}/\AND{} circuit $C_{\AND}$ uses at~most $h$ additions to~compute $Fx$ and add the sums involving~$z$, where $h=O(k)$ depends on~$F$ and~$G$ (\Cref{sec:construction}).
It~uses $k$ \AND{} gates for the products in~\eqref{eq:identity} and $o(k)$ further gates for precomputation and corrections, including the \AND{} gates for the monomials $x_jx_l$.

How can we~compare this with an~\XOR{} circuit $C_{\XOR}$ that may organize its computation quite differently?
Suppose $C_{\XOR}$ has $h+t$ gates.
By~turning selected gates into inputs and applying the transposition principle twice, we~obtain a~smaller circuit that computes $y,w$ from $x,Fx$ such that $Bx=y+Gw$ (\Cref{sec:description}).
It~has at~most $k+t$ gates and nonzero outputs in~total.

For how many lists can a~fixed smaller circuit satisfy $Bx=y+Gw$?
After fixing suitable auxiliary data, the condition on~a~single pair takes the form $a\odot b=f_1(a)+f_2(b)+f_3(a+b)$.
This test was inspired by~the linearity test of~Blum, Luby, and Rubinfeld~\cite{BLR93}, which checks whether $f(a)+f(b)+f(a+b)=0$.
By~the bound for the GHZ game (\Cref{lem:ghz}), for any three functions $f_1,f_2,f_3$, the sum $f_1(a)+f_2(b)+f_3(a+b)$ equals $a\odot b$ for at~most a~$2^{-\Omega(d)}$ fraction of~all pairs.
The main difficulty is~that the equations for different pairs are dependent, so~we~cannot simply raise this bound to~the $k$-th power.
Keeping track of~the linear constraints that earlier pairs impose on~later ones gives a~bound of~$2^{-\Omega(dk)}$ on~the fraction of~lists satisfying the equation (\Cref{lem:count}).
Counting the distinct linear maps computed by~these smaller circuits, we~show that for almost all lists, every $C_{\XOR}$ has $t>2k$ (\Cref{sec:proof}).
This gives a~saving of~at~least $(1-o(1))k$ gates, a~constant fraction of~the total.

\subsection{Preliminaries}\label{sec:preliminaries}

All logarithms are to~base two.
In~both circuit models, each output may be~an~input, a~gate, or~the constant zero at~no~extra cost.
In~the first two cases, we~call the output \emph{nonzero}.
We~count output positions with multiplicity, even when several of~them refer to~the same input or~gate.

For \XOR{} circuits, the transposition principle goes back to~Mityagin and Sadovskii~\cite[Lemma~1]{MS65}.
\begin{lemma}[{\cite[Observations~1.1 and~1.3]{JS13}}]\label{lem:transposition}
	Let an~\XOR{} circuit compute $Mx$, and let $N$ be~the total number of~its gates and nonzero outputs.
	Then some \XOR{} circuit computes $M\T v$ with at~most $N$ gates and nonzero outputs in~total.
\end{lemma}

We~also use the following standard counting bound.
It~follows from the proof of~\cite[Lemma~1.12]{Jukna12} by~observing that specifying $q$ nonzero outputs requires at~most $q\log n+O(n)$ additional bits.
\begin{lemma}\label{lem:short}
	Let $s=O(n)$.
	At~most $2^{s\log n+O(n)}$ matrices with $O(n)$ rows and $O(n)$ columns are computed by~\XOR{} circuits with at~most $s$ gates and nonzero outputs in~total.
\end{lemma}

The matrix that we~construct in~\Cref{sec:construction} is~not square.
The following lemma turns a~matrix into a~square matrix whose square is~the identity, and shows that the difference between $L$ and $C$ does not decrease.
\begin{lemma}\label{lem:square}
	Let $A\in\F^{s\times n}$ be~a~matrix with no~zero rows, and let $A'\in\F^{(n+s)\times(n+s)}$ be~the matrix of~the map $(v,y)\mapsto(v,\,y+Av)$, where $v\in\F^n$ and $y\in\F^s$.
	Then $A'$ is~a~square matrix with $(A')^2=I$, $C(A')\le C(A)+s$, and $L(A')\ge L(A)+s$.
\end{lemma}
\begin{proof}
	Note that $(A')^2=I$, since applying the map twice adds $Av$ to~$y$ twice.
	Also, given a~circuit for~$A$, we~get a~circuit for~$A'$ by~adding the bits of~$y$ to~its outputs with $s$ more \XOR{} gates, so~$C(A')\le C(A)+s$.

	For the last bound, consider an~optimal \XOR{} circuit for~$A'$.
	Every bit of~$y$ is~an~input of~some gate, since no~row of~$A$ is~zero, and hence every output $y_i+(Av)_i$ also depends on~$v$.
	So, setting the bits of~$y$ to~zero one by~one removes at~least one gate each time, and the remaining circuit computes $v$ and $Av$, where the outputs $v$ are inputs and need no~gates.
	Hence, $L(A)\le L(A')-s$.
\end{proof}

Finally, we~use the following theorem of~Braverman, Khot, and Minzer on~the GHZ game.
\begin{lemma}[{\cite{BKM26}}]\label{lem:ghz}
	There is~a~constant $\delta>0$ such that, for every $d\ge1$, all functions $f_1,f_2,f_3\colon\F^d\to\F^d$, and independent uniform $\alpha,\beta\in\F^d$,
	\[ \Pr_{\alpha,\beta}[\alpha\odot\beta=f_1(\alpha)+f_2(\beta)+f_3(\alpha+\beta)]\le 2^{-2\delta d}. \]
\end{lemma}
To~see how the lemma follows, put $\gamma=\alpha+\beta$.
In~the GHZ game on~$d$ coordinates, the three players receive $\alpha$, $\beta$, and~$\gamma$, respectively.
Each player returns a~vector in~$\F^d$ based only on~their own input.
They win if~and only if~the sum of~their answers equals the bitwise OR $\alpha\lor\beta\lor\gamma$.
Since $\alpha\lor\beta\lor\gamma=\alpha\odot\beta+\gamma$, the answers $f_1(\alpha)$, $f_2(\beta)$, and $f_3(\gamma)+\gamma$ win exactly when the equality in~\Cref{lem:ghz} holds.

%% file: sections/table.tex
\section{The Matrix and the Upper Bound for \XOR{}/\AND{} Circuits}\label{sec:construction}

Recall that we~want to~compute $(a_i\odot b_i)\cdot x$ for $k$ pairs $(a_i,b_i)$ of~vectors in~$\F^d$, where $x\in\F^d$ is~the input (the pairs $(a_i, b_i)$ will be~chosen later).
If~$d\le\log k$, then an~\XOR{} circuit can compute all $2^d$ parities of~$x$ with fewer than $k$ gates.
Thus, using a~separate \AND{} gate for each of~the $k$ products would already cost more than computing all the parities.
We~therefore take $d=\Theta(\log k)$ with a~large constant factor.
We~will want to~precompute the polynomials $Q_x(c)$ for all $c \in \F^{d}$, but now there are $2^d$ of~them, which is~much more than~$k$.
To~overcome this, fix a~sufficiently large even constant $r$, assume $r\mid d$, and split the $d$ coordinates into $r$ blocks of~length $d/r$.
The idea is~to~precompute everything only for vectors that are nonzero on~one or~two blocks, and then to~sum the precomputed values.
Write $c_p\in\F^{d/r}$ for block $p\in[r]$ of~$c\in\F^d$, and for $1\le p<q\le r$ let $c_{(p,q)}\in\F^d$ be~the vector that is~equal to~$c$ on~blocks $p$ and $q$ and is~zero on~all other blocks.
The term $c_jc_lx_jx_l$ of~$Q_x(c)$ appears in~$Q_x(c_{(p,q)})$ exactly when both coordinates $j,l$ lie in~blocks $p,q$.
This happens for one pair $(p,q)$ if~$j$ and $l$ are in~different blocks, and for $r-1$ pairs if~they are in~the same block.
Since $r$ is~even, both numbers are odd, so~over $\F$ every term survives exactly once:
\begin{equation}\label{eq:blocks}
	Q_x(c)=\sum_{p<q} Q_x(c_{(p,q)}).
\end{equation}
Precompute all polynomials $Q_x(c_{(p,q)})$, using $O(d^2)$ gates for each one; there are at~most $\binom r2 4^{d/r}$ of~them.
Also, to~compute $a_i \cdot x$ and $b_i \cdot x$ faster, we~can precompute all $r2^{d/r}$ parities $c_p\cdot x_p$ by~using $O(d)$ gates each.
For fixed $r$ this takes $O(d^2 4^{d/r})$ gates in~total.
We~want this number to~be~$o(k)$, so~we~set $k=d^3 4^{d/r}$; then $d=\frac r2\log k-O(\log\log k)$.

\paragraph{The matrix $A$.}
After this precomputation, how many gates does $C_{\AND}$ need for one parity $(a_i\odot b_i)\cdot x$?
Write $c_i^1=a_i$, $c_i^2=b_i$, and $c_i^3=a_i+b_i$.
By~\eqref{eq:identity} and \eqref{eq:blocks},
\begin{equation}\label{eq:parity}
	(a_i\odot b_i)\cdot x=(a_i\cdot x)(b_i\cdot x)+\sum_{\tau\in[3]}\ \sum_{p<q}Q_x\left(c^\tau_{i,(p,q)}\right).
\end{equation}
So, $C_{\AND}$ computes each of~$a_i\cdot x$ and $b_i\cdot x$ by~adding $r$ precomputed parities of~blocks, multiplies them, and then adds $3\binom r2$ precomputed polynomials.
However, $C_{\XOR}$ needs much less!
It~just adds the $r$ precomputed parities of~the blocks of~$a_i\odot b_i$.
Hence, we~save nothing yet.
We~therefore extend the linear map so~that the auxiliary computations of~$C_{\AND}$ also contribute to~the outputs of~the extended map.

For the parities $a_i\cdot x$ and $b_i\cdot x$, this is~easy: we~can just make them outputs, together with all their partial sums over the first $p$ blocks.
Formally, let $F$ be~the matrix with $2(r-1)k$ rows, one for every $i\in[k]$, every $\tau\in[2]$ (that~is, for $a_i$ and for $b_i$), and every $p\in\{2,\ldots,r\}$.
The row $(i,\tau,p)$ asks to~output the parity of~$c_i^\tau$ on~the first $p$ blocks:
\[ (Fx)_{i,\tau,p}=\sum_{q=1}^p c^\tau_{i,q}\cdot x_q. \]
For $p=r$, this is~$a_i\cdot x$ or~$b_i\cdot x$.
Some of~these outputs coincide, and an~output with a~single one is~just an~input bit.
So, let $f\le2(r-1)k$ be~the number of~distinct rows of~$F$ with at~least two ones.
Then $C_{\XOR}$ needs a~separate gate for each of~these $f$ outputs.
And $C_{\AND}$ computes $Fx$ with at~most $f$ additions, since every partial sum is~the previous partial sum plus a~precomputed parity of~one block.

For the polynomials $Q_x$, this does not work, since they are quadratic and cannot be~outputs.
Instead, for every polynomial $Q_x(c^\tau_{i,(p,q)})$ in~\eqref{eq:parity}, we~could introduce a~new input bit and add it~to~the output $(a_i\odot b_i)\cdot x$.
Then $C_{\XOR}$ has to~add $3\binom r2$ new bits to~every output.
However, $C_{\AND}$ now does twice as~much: for every new bit, it~adds both the bit and the polynomial.
To~avoid this, we~use the fact that the number of~polynomials is~small: for fixed $\tau$ and $(p,q)$, the $k$ outputs use at~most $4^{d/r}$ different polynomials $Q_x(c^\tau_{i,(p,q)})$, which is~much less than~$k$.
So, we~sort the outputs by~$c^\tau_{i,(p,q)}$ and add to~the output at~position $h$ not one new bit but the sum of~the first $h$ new bits.
Then it~suffices to~change a~new bit only at~the positions where the polynomial changes, and all later sums change with~it.

Formally, for each $\tau\in[3]$ and pair of~blocks $(p,q)$ with $1\le p<q\le r$, we~sort the rows $i\in[k]$ by~$c^\tau_{i,(p,q)}$ in~lexicographic order (rows with equal vectors go in~the order of~their indices), and let $\rho_{\tau,(p,q)}(i)\in[k]$ be~the position of~row $i$ in~this order.
Each such order gets its own~$k$ input bits $z_{\tau,(p,q),1},\ldots,z_{\tau,(p,q),k}$, so~there are $m=3\binom r2 k$ new inputs $z\in\F^m$.
Our linear map is
\[ A(x,z)=(Fx,\ Bx+Gz). \]
Here $F$ is~defined above, $B$ is~the matrix with rows $a_i\odot b_i$, that~is, $(Bx)_i=(a_i\odot b_i)\cdot x$, and $G$ adds to~every row $i\in[k]$ one sum from each sorted order:
\[ (Gz)_i=\sum_{\tau\in[3],\,p<q}\ \sum_{j\le\rho_{\tau,(p,q)}(i)}z_{\tau,(p,q),j}. \]

\paragraph{The circuit $C_{\AND}$.}
We~now show that $A$ has a~small circuit of~\XOR{} and \AND{} gates.
Recall that $f$ is~the number of~distinct rows of~$F$ with at~least two ones, and that $G$ has $m=3\binom r2k$ columns, one for every bit of~$z$.
\begin{lemma}\label{lem:upper}
	For every list of~pairs $(a_1,b_1),\ldots,(a_k,b_k)$,
	\begin{equation}\label{eq:upper}
		C(A)\le f+m+g+k+o(k),
	\end{equation}
	where $g$ is~the number of~distinct columns of~$G$ with at~least two ones.
	Moreover, this bound is~achieved by~a~circuit $C_{\AND}$ of~\XOR{} and \AND{} gates that has at~most one \AND{} gate on~every path from an~input to~an~output.
\end{lemma}
\begin{proof}
	The circuit $C_{\AND}$ computes $A(x,z)$ in~five steps.
	\begin{enumerate}
		\item Precompute the parities $c_p\cdot x_p$ for all blocks $p\in[r]$ and all $c_p\in\F^{d/r}$, and the polynomials $Q_x(c_{(p,q)})$ for all pairs of~blocks $p<q$ and all $c\in\F^d$.
		\item For all $\tau\in[3]$, $p<q$, and $j\in[k]$, compute the bit
		\[ z'_{\tau,(p,q),j}=z_{\tau,(p,q),j}+Q_x(u_{j-1})+Q_x(u_j), \]
		where $u_j\in\F^d$ is~the vector $c^\tau_{i,(p,q)}$ of~the row $i$ with $\rho_{\tau,(p,q)}(i)=j$, and $u_0=0$.
		\item Compute $Fx$.
		\item Compute the products $(a_i\cdot x)(b_i\cdot x)$ for all $i\in[k]$.
		\item Compute the $k$ sums $Gz'$ and add them to~the products $(a_i\cdot x)(b_i\cdot x)$, which gives $Bx+Gz$.
	\end{enumerate}
	Below, we~explain why these steps compute $A(x,z)$ and how many gates each of~them takes.

	The first step takes $O(d^24^{d/r})=o(k)$ gates, as~shown at~the beginning of~this section.
	For the second step, fix $\tau\in[3]$ and a~pair of~blocks $(p,q)$.
	In~the sum of~the first $h\in[k]$ bits of~$z'$, the two occurrences of~$Q_x(u_j)$ in~summands $j$ and $j+1$ cancel for each $1\le j<h$.
	Since $Q_x(u_0)=0$, we~get
	\[ \sum_{j=1}^h z'_{\tau,(p,q),j}=Q_x(u_h) + \sum_{j=1}^h z_{\tau,(p,q),j}. \]
	That~is, the row at~position $h$ gets its polynomial and the needed prefix sum of~$z_{\tau, (p, q), j}$.
	Since the rows are sorted, $u_{j-1}\ne u_j$ for at~most $4^{d/r}$ positions~$j$, and $z'_{\tau,(p,q),j}=z_{\tau,(p,q),j}$ for all other positions.
	Each position where $u_{j-1}\ne u_j$ takes at~most two additions, so~computing $z'$ for all $3\binom r2$ orders takes at~most $6\binom r2 4^{d/r} = o(k)$ additions.

	In~the third step, we~compute the rows of~$F$ in~increasing order of~$p=2,\ldots,r$: every partial sum is~either already available or~is~the previous partial sum plus a~precomputed parity of~one block, so~computing $Fx$ takes at~most $f$ additions.
	The fourth step takes $k$ \AND{} gates, since both parities $a_i\cdot x$ and $b_i\cdot x$ are already computed as~outputs of~$Fx$.

	The fifth step indeed gives $Bx+Gz$: by~the second step, $(Gz')_i$ is~$(Gz)_i$ plus the polynomials $Q_x(c^\tau_{i,(p,q)})$ for all $\tau\in[3]$ and $p<q$, and, by~\eqref{eq:parity}, these polynomials plus the product $(a_i\cdot x)(b_i\cdot x)$ give $(Bx)_i$.

	It~remains to~show that the fifth step takes at~most $m+g$ additions.
	In~this step, the circuit computes the matrix $(I\ G)$, where the $k\times k$ identity matrix~$I$ is~for the $k$ products and $G$ is~for the bits of~$z'$.
	Consider its transpose $(I\ G)\T$: it~maps $v\in\F^k$ to~$v$ and $G\T v$.
	The entry of~$G\T v$ for the bit $z_{\tau,(p,q),j}$ is~the sum of~$v_i$ over the rows~$i$ at~positions $j,\ldots,k$ of~the order $(\tau,(p,q))$.
	We~compute these entries in~decreasing order of~$j=k,\ldots,1$: for $j=k$, this is~an~input, and for $j<k$, each new entry is~the already computed entry for position $j+1$ plus one bit of~$v$.
	So, $G\T v$ takes one addition for every distinct column of~$G$ with at~least two ones, that~is, $g$ gates, and this circuit has $k+m$ outputs.
	By~\Cref{lem:transposition}, some circuit computes $(I\ G)$ with at~most $g+k+m$ gates and nonzero outputs in~total; all its $k$ outputs are nonzero, so~it~has at~most $m+g$ gates.

	Altogether, the number of~gates of~$C_{\AND}$ is~at~most
	\[ \underbrace{f}_{\text{computing }Fx}+\underbrace{m+g}_{\text{adding }Gz'}+\underbrace{k}_{\text{products}}+o(k). \]
	Finally, the only \AND{} gates in~$C_{\AND}$ compute $x_jx_l$ in~precomputation or~multiply two parities $(a_i\cdot x)(b_i\cdot x)$, so~every path uses at~most one \AND{} gate.
\end{proof}

%% file: sections/description.tex
\section{Lower Bound for \XOR{} Circuits}\label{sec:xor}

By~\eqref{eq:upper}, the circuit $C_{\AND}$ computes $A$ with at~most $f+m+g+(1+o(1))k$ gates, where $f+m+g$ is~the quantity $h$ from the proof overview.
Fix a~list $\sigma=((a_1,b_1),\ldots,(a_k,b_k))$ of~$k$ pairs of~vectors in~$\F^d$, let $C_{\XOR}$ be~an~optimal \XOR{} circuit for the corresponding matrix~$A$, and write $L(A)=f+m+g+t$.
In~this section, we~show that $t>2k$ for almost all lists~$\sigma$, and derive \Cref{thm:main} from this.

\subsection{Short Encodings of~\XOR{} Circuits}\label{sec:description}

The circuit $C_{\XOR}$ determines the matrix~$A$ and hence the list~$\sigma$, since $F$ contains both $a_i$ and $b_i$ for each~$i$.
Encoding the entire circuit would be~too expensive.
We~keep only the $k$ outputs $Bx+Gz$.
By~turning selected gates into inputs and transposing the circuit twice, we~reduce the total number of~gates and nonzero outputs by~at~least $f+m+g$.
For $t=O(k)$, the linear map computed by~the resulting circuit $C'_{\XOR}$ can be~specified using $(k+t)\log k+O(k)$ bits.
This map need not determine $\sigma$ uniquely, but in~\Cref{sec:lowerbound} we~show that it~is~compatible with only a~small fraction of~all lists.
Thus, if~$t$ were small for every~$\sigma$, there would be~too few such maps to~cover all lists.

\begin{lemma}\label{lem:encoding}
	Let $\sigma=((a_1,b_1),\ldots,(a_k,b_k))$ be~a~list of~$k$ pairs of~vectors in~$\F^d$, and let $L(A)=f+m+g+t$ for the corresponding matrix~$A$.
	Then there is~an~\XOR{} circuit $C'_{\XOR}$ that computes, from the bits of~$x\in\F^d$ and the entries of~$Fx\in\F^{2(r-1)k}$, two vectors $y\in\F^k$ and $w\in\F^m$ such that
	\begin{equation}\label{eq:cut}
		Bx=y+Gw,
	\end{equation}
	and the number of~gates of~$C'_{\XOR}$ plus the number of~its outputs that are not the constant zero is~at~most $k+t$.
\end{lemma}
\begin{proof}
	The idea is~that $C'_{\XOR}$ is~$C_{\XOR}$ but with $Fx$ and $z$ removed (note that to~remove $z$, we~need to~transpose the circuit, so~that the bits of~$z$ become outputs).

	The matrix~$F$ has $f$ distinct rows with at~least two ones, so~$C_{\XOR}$ computes them at~$f$ distinct gates.
	We~turn these gates into inputs and keep only the $k$ outputs $Bx+Gz$; at~most $m+g+t$ gates remain.
	Now the circuit has two kinds of~inputs: the bits of~$z$, and the vector $u\in\F^{d+f}$ of~all other inputs, that~is, the $d$ bits of~$x$ and the $f$ new inputs.
	Since the replaced gates depend only on~$x$, the coefficient matrix of~$z$ remains~$G$.
	The circuit thus computes $Pu+Gz$, with $Pu=Bx$ when the new inputs receive the corresponding entries of~$Fx$.

	By~\Cref{lem:transposition}, some \XOR{} circuit computes $P\T v$ and $G\T v$ for $v\in\F^k$ with at~most $(m+g+t)+k$ gates and nonzero outputs in~total.
	All $m$ outputs $G\T v$ are nonzero, since no~column of~$G$ is~zero, and $G\T$ has $g$ distinct rows with at~least two ones, which are computed at~$g$ distinct gates.
	As~before, we~turn these gates into inputs and remove the $m$ outputs $G\T v$.
	The circuit now gets $\gamma=G\T v$ as~an~input, uses at~most $g$ of~its entries, and has at~most $k+t$ gates and nonzero outputs in~total.
	As~a~function of~$v$ and~$\gamma$, it~computes $Rv+S\gamma$ for some matrices $R$ and~$S$, and $P\T=R+SG\T$, since for $\gamma=G\T v$ this is~$P\T v$.

	Finally, we~apply \Cref{lem:transposition} once more and get a~circuit $C'_{\XOR}$ with at~most $k+t$ gates and nonzero outputs in~total that computes $y=R\T u$ and $w=S\T u$.
	For each of~the $f$ new inputs, we~choose one corresponding entry of~$Fx$, leaving all other entries unused.
	With $u$ consisting of~$x$ and these $f$ entries, we~get $y+Gw=(R\T+GS\T)u=Pu=Bx$.
\end{proof}

So, for every list~$\sigma$, some circuit with at~most $k+t$ gates and nonzero outputs in~total satisfies~\eqref{eq:cut}.
This circuit has $O(k)$ inputs, the bits of~$x$ and the entries of~$Fx$, and $O(k)$ outputs, the entries of~$y$ and~$w$.
By~\Cref{lem:short}, for $t=O(k)$, all such circuits compute at~most $2^{(k+t)\log k+O(k)}$ distinct matrices.

%% file: sections/counting.tex
\subsection{Every Circuit Fits Few Lists}\label{sec:lowerbound}

In~this subsection, we~show that one circuit as~in~\Cref{lem:encoding} cannot be~the circuit $C'_{\XOR}$ of~many lists~$\sigma=((a_1,b_1),\ldots,(a_k,b_k))$.
For a~list~$\sigma$, let $F^\sigma$, $B^\sigma$, and~$G^\sigma$ be~the matrices $F$, $B$, and~$G$ of~$\sigma$.
Fix an~\XOR{} circuit whose inputs are the bits of~$x\in\F^d$ and $2(r-1)k$ more bits corresponding to~$F^\sigma x$, and whose outputs are two vectors $y\in\F^k$ and $w\in\F^m$.
We~say that the circuit \emph{fits}~$\sigma$ if~$B^\sigma x=y+G^\sigma w$ for every $x\in\F^d$, where $y$ and~$w$ are the outputs of~the circuit on~the inputs $x$ and~$F^\sigma x$.

Since the circuit consists of~\XOR{} gates only, its outputs are linear functions of~$x$: there are matrices $Y^\sigma\in\F^{k\times d}$ and $W^\sigma\in\F^{m\times d}$ such that $y=Y^\sigma x$ and $w=W^\sigma x$ for every~$x$.
So, the circuit fits~$\sigma$ if~and only if~$B^\sigma=Y^\sigma+G^\sigma W^\sigma$.

Now, consider row~$i \in [k]$ of~$B^\sigma$: it~is~$a_i\odot b_i$, and row~$i$ of~$G^\sigma$ has ones in~the columns $j\le\rho_{\tau,(p,q)}(i)$ of~every order $(\tau,(p,q))$, where $\rho_{\tau,(p,q)}(i)$ is~the position of~row~$i$ in~this sorted order of~$\sigma$.
Hence, the circuit fits~$\sigma$ if~and only~if, for every $i\in[k]$,
\begin{equation}\label{eq:prediction}
	a_i\odot b_i=Y^\sigma_i+\sum_{\tau\in[3],\,p<q}\ \sum_{j\le\rho_{\tau,(p,q)}(i)}W^\sigma_{\tau,(p,q),j},
\end{equation}
where $Y^\sigma_i\in\F^d$ and $W^\sigma_{\tau,(p,q),j}\in\F^d$.

Recall that the circuit is~fixed, and we~want to~count the lists~$\sigma$ that it~fits, that~is, the lists for which~\eqref{eq:prediction} holds for every $i\in[k]$.
The right-hand side of~\eqref{eq:prediction} depends on~$\sigma$ in~two ways.
First, the vectors $Y^\sigma_i$ and $W^\sigma_{\tau,(p,q),j}$ depend on~$\sigma$, since the circuit gets the entries of~$F^\sigma x$ as~inputs.
Second, the positions $\rho_{\tau,(p,q)}(i)$, which say which of~these vectors are added, are the positions in~the sorted orders of~$\sigma$.
To~see the idea, we~first look at~the simplest case, where only the second dependence is~present: suppose that the circuit does not use the entries of~$F^\sigma x$ at~all, so~that $Y^\sigma_i$ and $W^\sigma_{\tau,(p,q),j}$ are the same for all~$\sigma$, and that all rows of~$\sigma$ except row~$i$ are fixed.
Then the right-hand side of~\eqref{eq:prediction} depends on~the pair $(a_i,b_i)$ only through the positions $\rho_{\tau,(p,q)}(i)$, which depend only on~$a_i$ for $\tau=1$, on~$b_i$ for $\tau=2$, and on~$a_i+b_i$ for $\tau=3$.
So, the equation~\eqref{eq:prediction} of~row~$i$ has the form
\[ a_i\odot b_i=f_1(a_i)+f_2(b_i)+f_3(a_i+b_i) \]
for three functions $f_1,f_2,f_3\colon\F^d\to\F^d$.
By~\Cref{lem:ghz}, this equality holds for at~most a~$2^{-2\delta d}$ fraction of~all pairs $(a_i,b_i)$.

Even if~the circuit ignores $F^\sigma x$, this bound assumes that all other rows are fixed.
We~cannot simply multiply these bounds, since the position of~row~$i$ in~a~sorted order may depend on~later rows.
We~first remove this dependence by~recording how often each value occurs in~each order.
We~then use linear equations to~keep track of~the restrictions that earlier rows impose on~later rows through $F^\sigma x$.

\begin{lemma}\label{lem:count}
	Every \XOR{} circuit fits at~most $2^{2dk-\delta dk+O(k)}$ lists~$\sigma$.
\end{lemma}
\begin{proof}
	Fix an~\XOR{} circuit.
	For each order $(\tau,(p,q))$, write $u_i=c^\tau_{i,(p,q)}$ for the value by~which we~sort row~$i$.
	Recall that we~break ties by~row index. Thus the position of~row~$i$ is~the number of~rows with a~smaller value in~the whole list plus the number of~rows with value $u_i$ among rows $1,\ldots,i$.

	For each order, fix a~table $N$ giving the number $N(u)$ of~occurrences of~each of~the $4^{d/r}$ possible values~$u$.
	There are at~most $(k+1)^{3\binom r2 4^{d/r}}=2^{o(k)}$ choices of~all these tables.
	Using the table for each order, define on~\emph{every} list
	\[
		\widehat\rho_{\tau,(p,q)}(i)=\min\left\{k,\ \sum_{u<u_i}N(u)+\bigl|\{j\le i\colon u_j=u_i\}\bigr|\right\}.
	\]
	This position depends only on~the first $i$ rows and agrees with $\rho_{\tau,(p,q)}(i)$ whenever the list has the prescribed counts.

	For the rest of~the proof, we~use $\widehat\rho$ in~place of~$\rho$ in~\eqref{eq:prediction}.
	We~count all lists satisfying these modified equations, without requiring the lists to~have the prescribed counts.
	Every list that the circuit fits is~counted when we~choose its own tables.

	Suppose that the pairs $(a_1, b_1), \ldots, (a_{i - 1}, b_{i - 1})$ are chosen.
	A~\emph{completion} is~a~choice of~the pairs of~the rows $i,\ldots,k$, and $\mathcal S$ is~the set of~completions for which the equations~\eqref{eq:prediction} of~the rows $1,\ldots,i-1$ hold.
	For $i=1$, the set $\mathcal S$ consists of~all $2^{2dk}$ lists~$\sigma$.

	We~first show that $\mathcal S$ is~the set of~solutions of~a~system of~linear equations.
	In~the equation~\eqref{eq:prediction} of~a~row $i'<i$, the positions $\widehat\rho_{\tau,(p',q')}(i')$ are known, since they depend only on~the rows $1,\ldots,i'$.
	So, the equation says that $a_{i'}\odot b_{i'}$ is~the sum of~$Y^\sigma_{i'}$ and of~a~fixed set of~the vectors $W^\sigma_{\tau,(p',q'),h}$.
	Each of~the vectors $Y^\sigma_{i'}$ and $W^\sigma_{\tau,(p',q'),h}$ is~a~sum of~unit vectors and rows of~$F^\sigma$, and this sum is~fixed by~the circuit.
	All vectors in~the equation are in~$\F^d$, so~they consist of~$r$ blocks; we~look at~the equation in~one block $p\in[r]$.
	In~this block, the row $(j,\tau',q)$ of~$F^\sigma$ is~$a_{j,p}$ or~$b_{j,p}$ if~$p\le q$, and zero otherwise.
	Hence, in~block~$p$ the equation says that a~sum of~some of~the blocks $a_{j,p}$ and $b_{j,p}$ of~the rows $j\ge i$ is~equal to~a~known vector.
	That~is, for every block~$p$, we~have a~system of~linear equations whose unknowns are the vectors $a_{j,p},b_{j,p}\in\F^{d/r}$ of~the rows $j\ge i$ and whose coefficients are bits.

	Now we~choose the pair $(a,b) \in \F^{2d}$ of~row~$i$.
	Let $\mathcal S_{a,b}$ be~the set~$\mathcal S$ after this choice, that~is, the set of~completions in~$\mathcal S$ that start with $(a,b)$ and satisfy the equation~\eqref{eq:prediction} of~row~$i$.
	We~claim that, for every choice of~the first $i-1$ pairs,
	\begin{equation}\label{eq:weight}
		\sum_{a,b}\sqrt{|\mathcal S_{a,b}|}\le\sqrt{|\mathcal S|}\,2^{d-\delta d+r},
	\end{equation}
	where the sum is~over all $2^{2d}$ pairs $(a,b)$.

	Note that this claim implies the lemma.
	Indeed, for $j=0,\ldots,k$, let $\Phi_j$ be~the sum of~$\sqrt{|\mathcal S|}$ over all choices of~the first $j$ pairs, where $\mathcal S$ is~the set for these $j$ pairs.
	Before any pair is~chosen, $\mathcal S$ consists of~all $2^{2dk}$ lists, so~$\Phi_0=2^{dk}$.
	Summing~\eqref{eq:weight} over all choices of~the first $i-1$ pairs, we~get $\Phi_i\le2^{d-\delta d+r}\,\Phi_{i-1}$, and hence $\Phi_k\le2^{dk}\cdot2^{(d-\delta d+r)k}=2^{2dk-\delta dk+O(k)}$.
	When all $k$ pairs are chosen, $|\mathcal S|$ is~one if~all the modified equations hold and zero otherwise, so~$\Phi_k$ counts the solutions for the fixed tables.
	Summing this bound over the $2^{o(k)}$ choices of~tables gives at~most $2^{2dk-\delta dk+O(k)}$ lists in~total.

	To~prove~\eqref{eq:weight}, assume that $\mathcal S$ is~nonempty.
	Recall that $\mathcal S$ is~the set of~solutions of~a~system of~linear equations.
	When we~fix the pair $(a,b)$ of~row~$i$, a~system for the later rows remains, and $(a,b)$ changes only its right-hand sides.
	So, for every $(a,b)$, the number of~completions in~$\mathcal S$ that start with $(a,b)$ is~either zero or~the same number~$M$.
	We~call $(a,b)$ feasible in~the second case.
	Therefore, there are $|\mathcal S|/M$ feasible pairs.

	Now we~describe these $M$ completions.
	The unknowns of~the system for the later rows are the blocks $a_{j,p}$ and $b_{j,p}$ of~the rows $j>i$.
	We~solve this system by~Gaussian elimination.
	It~splits the unknowns into two groups: the \emph{free} unknowns, which can take arbitrary values, and all other unknowns, which are then determined.
	Namely, in~every block~$p$, each of~the other unknowns is~equal to~a~known vector plus a~fixed sum of~free unknowns and of~$a_p$ and~$b_p$.
	Which unknowns are free does not depend on~$(a,b)$, since $(a,b)$ changes only the right-hand sides.
	Let $\theta$ be~a~choice of~values of~all free unknowns; there are $M$ such choices.
	So, a~feasible pair $(a,b)$ and a~choice~$\theta$ determine all later rows, that~is, one completion in~$\mathcal S$ that starts with $(a,b)$.

	Next, we~show that, for every~$\theta$, the equation of~row~$i$ holds for few pairs $(a,b)$.
	Fix~$\theta$.
	For every feasible pair $(a,b)$, each block~$p$ of~every row $j>i$ is~a~known vector plus a~fixed sum of~$a_p$ and~$b_p$.
	These affine expressions are defined for all pairs $(a,b)$, so~we~can use them to~define the functions in~\Cref{lem:ghz} on~their full domains.
	We~substitute this into the equation~\eqref{eq:prediction} of~row~$i$.
	In~block~$p$, the vector $Y^\sigma_i$ and every vector $W^\sigma_{\tau,(p',q'),h}$ become a~known vector plus a~fixed sum of~$a_p$ and~$b_p$.
	Which of~the vectors $W^\sigma_{\tau,(p',q'),h}$ appear in~the equation is~determined by~the positions $\widehat\rho_{\tau,(p',q')}(i)$, which depend only on~$a$ for $\tau=1$, only on~$b$ for $\tau=2$, and only on~$a+b$ for $\tau=3$.
	So, the known vectors add up~to~$f_{1,p}(a)+f_{2,p}(b)+f_{3,p}(a+b)$ for three functions, and the copies of~$a_p$ and $b_p$ add up~to~$\lambda_pa_p+\mu_pb_p$ for two bits $\lambda_p,\mu_p$.
	Hence the equation~\eqref{eq:prediction} of~row~$i$ in~block $p$ reads
	\[ a_p\odot b_p=f_{1,p}(a)+f_{2,p}(b)+f_{3,p}(a+b)+\lambda_p a_p+\mu_p b_p. \]
	The bits $\lambda_p,\mu_p$ may depend on~$(a,b)$, but over all $r$ blocks they take at~most $2^{2r}$ values.
	Fix one of~these values.
	Then $\lambda_pa_p$ goes into $f_{1,p}(a)$ and $\mu_pb_p$ goes into $f_{2,p}(b)$, and the equations of~all $r$ blocks together have the form $a\odot b=f_1(a)+f_2(b)+f_3(a+b)$.
	By~\Cref{lem:ghz}, at~most $2^{2d-2\delta d}$ pairs $(a,b)$ satisfy~it.
	So, for the fixed~$\theta$, at~most $2^{2d-2\delta d+2r}$ pairs $(a,b)$ satisfy the equation of~row~$i$.

	Finally, we~count the completions in~$\mathcal S$ that satisfy the equation of~row~$i$ in~two ways.
	Among the completions that start with $(a,b)$, there are $|\mathcal S_{a,b}|$ of~them, so~their total number is~$\sum_{a,b}|\mathcal S_{a,b}|$.
	On~the other hand, for each of~the $M$ choices of~$\theta$, there are at~most $2^{2d-2\delta d+2r}$ of~them, so~$\sum_{a,b}|\mathcal S_{a,b}|\le M\,2^{2d-2\delta d+2r}$.
	Moreover, $\mathcal S_{a,b}$ is~empty unless $(a,b)$ is~feasible, so~at~most $|\mathcal S|/M$ terms of~this sum are nonzero.
	Hence, by~the Cauchy--Schwarz inequality,
	\[ \left(\sum_{a,b}\sqrt{|\mathcal S_{a,b}|}\right)^2\le\frac{|\mathcal S|}{M}\cdot M\,2^{2d-2\delta d+2r}=|\mathcal S|\,2^{2d-2\delta d+2r}, \]
	which gives~\eqref{eq:weight}.
\end{proof}

\subsection{Proof of~the Main Theorem}\label{sec:proof}

\begin{samepage}
\thmmain*
\end{samepage}
\begin{proof}
	Fix an~even integer $r$ such that $6/r<\delta$, where $\delta$ is~the constant from~\Cref{lem:ghz}.
	Let $d$ tend to~infinity through multiples of~$r$, and put $k=k_d=d^3 4^{d/r}$.
	Choose a~list~$\sigma$ uniformly at~random and write $L(A)=f+m+g+t$.

	By~\Cref{lem:encoding}, every list with $t\le2k$ is~fit by~a~circuit with $O(k)$ inputs and outputs and at~most $3k$ gates and nonzero outputs in~total.
	By~\Cref{lem:short}, these circuits compute at~most $2^{3k\log k+O(k)}$ distinct matrices.
	Two circuits computing the same matrix on~the formal inputs fit the same lists.
	By~\Cref{lem:count}, each such matrix accounts for at~most $2^{2dk-\delta dk+O(k)}$ lists.
	Dividing by~the total number $2^{2dk}$ of~lists, we~get
	\[
		\Pr[t\le2k]\le 2^{3k\log k-\delta dk+O(k)}
		=2^{(6/r-\delta)dk+O(k\log d)}=2^{-\Omega(dk)},
	\]
	since $\log k=2d/r+3\log d$.

	Fix any list with $t>2k$.
	Then $L(A)>f+m+g+2k$, while the circuit $C_{\AND}$ of~\Cref{lem:upper} uses at~most $f+m+g+(1+o(1))k$ gates.
	Thus $C_{\AND}$ saves at~least $(1-o(1))k$ gates.

	Delete the zero rows of~$A$, keeping the notation~$A$ for the resulting matrix.
	This leaves $L(A)$ unchanged, since zero outputs are free.
	Let $s$ be~the number of~remaining rows.
	All $k$ rows involving $G$ are nonzero and $F$ has $2(r-1)k$ rows, so~$k\le s\le(2r-1)k$.
	Apply~\Cref{lem:square} to~the resulting matrix.
	Since $m=3\binom r2 k$, we~obtain an~involution of~order
	\[ d+m+s\le d+\left(3\binom r2+2r-1\right)k_d=:D_d. \]
	The construction adds $s$~\XOR{} gates to~$C_{\AND}$ and increases the \XOR{} complexity by~at~least~$s$.
	Hence it~preserves the saving and the bound of~one \AND{} gate per path.
	Since $f\le2(r-1)k$ and $g\le m$, the new circuit has size
	\[ H\le f+m+g+k+s+o(k)=O(k). \]
	In~the notation of~\Cref{lem:square}, the $s$ outputs $y_i+(Av)_i$ are distinct and each depends on~at~least two inputs.
	Thus even a~circuit with arbitrary binary gates needs at~least $s$ gates.

	For any sufficiently large~$n$, take the largest positive multiple~$d$ of~$r$ with $D_d\le n$.
	Since $k_{d+r}/k_d=4(1+r/d)^3\to4$, we~have $D_{d+r}/D_d\to4$.
	Thus $D_d\le n<D_{d+r}$ implies $k_d=\Theta(n)$.
	Pad the involution with an~identity block to~obtain an~$n\times n$ matrix~$A_n$ with $A_n^2=I$.
	This preserves both complexities, since the extra inputs can be~wired directly to~the outputs and, conversely, can be~set to~zero to~recover the original map.
	Consequently, $k\le s\le C(A_n)\le H=O(k)$, so~$C(A_n)=\Theta(n)$.
	Since $H=O(k)$, there is~a~constant $\varepsilon>0$ such that, for all sufficiently large~$n$,
	\[ L(A_n)\ge H+(1-o(1))k>(1+\varepsilon)H\ge(1+\varepsilon)C(A_n). \qedhere \]
\end{proof}

\begin{remark}[A randomized construction]
	Given a~sufficiently large~$n$, choose $d$ and $k$ as~above and sample the $k$ pairs of~$\sigma$ independently and uniformly from $\F^d\times\F^d$.
	This takes $2dk=\Theta(n\log n)$ random bits.
	Building $F$, $B$, and~$G$, deleting zero rows, forming the involution, and padding it~to~size~$n$ all take polynomial time in~$n$.
	The algorithm need not compute~$t$.
	By~the proof above, it~succeeds whenever $t>2k$, so~it~fails with probability at~most $2^{-\Omega(dk)}=2^{-\Omega(n\log n)}$.
\end{remark}

%% file: sections/ai_disclosure.tex
\clearpage
\section*{AI Disclosure}

We~use the template proposed in~the working group report on~AI and TCS~\cite{AITCS2026}.

\begin{flushleft}
	\renewcommand{\arraystretch}{1.3}
	\begin{tabular}{@{}l@{\qquad}c@{}}
		\textbf{Activity} & \textbf{AI used} \\
		Asking the research question & No \\
		Coming up with the approach & Yes \\
		Proof development & Yes \\
		Writing and exposition & Yes \\
		Checking for bugs & Yes \\
		Other supporting tasks & Yes \\
	\end{tabular}
\end{flushleft}

\paragraph{Details.}
AI tools helped us~find the approach to~the separation and develop the proof.
We~used OpenAI's ChatGPT and Codex to~refine the counting argument, check that the construction works for all sufficiently large~$n$, verify references, and draft parts of~the paper.
We~also used Codex to~write tests for small instances and Anthropic's Claude to~simplify the proof of~the lower bound and rewrite the introduction.
The authors take full responsibility for all statements in~the paper.